\documentclass[twocolumn,trackchanges]{aastex701}

\usepackage{graphicx}
\usepackage{subfigure}
\usepackage{blindtext}
\usepackage{amsmath}
\usepackage{xcolor}
\usepackage{color,soul}
\usepackage{caption}
\usepackage{subcaption}
\usepackage{placeins}

\usepackage{booktabs}

\begin{document}

\title{Decoupling the Effects of Solar Cycle and Heliocentric Distance on CME Properties}

\author[0009-0001-9318-0631]{Yakub Olufadi}
\affiliation{Space Science Center and Department of Physics, University of New Hampshire, Durham, NH 03824, USA}
\email{yakub.olufadi@unh.edu}
\correspondingauthor{Yakub Olufadi}
\email{yakub.olufadi@unh.edu}

\author[0000-0002-0973-2027]{Nada Al-Haddad}
\affiliation{Space Science Center and Department of Physics, University of New Hampshire, Durham, NH 03824, USA}
\email{nada.al-haddad@unh.edu}

\author[0000-0002-1890-6156]{Noé Lugaz}
\affiliation{Space Science Center and Department of Physics, University of New Hampshire, Durham, NH 03824, USA}
\email{noe.lugaz@unh.edu}

\author[0000-0001-8780-0673]{Charles J. Farrugia}
\affiliation{Space Science Center and Department of Physics, University of New Hampshire, Durham, NH 03824, USA}
\email{charles.farrugia@unh.edu}

\author[0000-0002-5996-0693]{Bin Zhuang}
\affiliation{Space Science Center and Department of Physics, University of New Hampshire, Durham, NH 03824, USA}
\email{bin.zhuang@unh.edu}

\author[0009-0001-4878-9157]{Sahanaj A.~Banu}
\affiliation{Space Science Center and Department of Physics, University of New Hampshire, Durham, NH 03824, USA}
\email{sahanaj.banu@unh.edu}

\author[0000-0001-6868-4152]{Christian Möstl}
\affiliation{Austrian Space Weather Office, GeoSphere Austria, Graz, Austria}
\email{christian.moestl@outlook.com}

\begin{abstract}
The evolution of coronal mass ejections (CMEs) in the inner heliosphere has been investigated through single and multiple spacecraft observations, establishing the typical  radial trend in their magnetic, plasma, and expansion properties. 
Previous studies have also shown that CME characteristics at 1~au differ between different phases of the solar cycle. However, it remains unclear whether the radial evolution of the CME properties itself varies with the solar cycle phase. 
Here, we investigate the radial evolution of CMEs measured in situ during the different solar cycle phases using measurements from the Parker Solar Probe, Solar Orbiter, MESSENGER, Venus Express, STEREO-A and -B, {\it Wind}, and Juno as reported in the HELIO4CAST catalog. The results reveal statistically significant solar-cycle dependence in the radial relationships of several CME properties, including the mean magnetic field strength, front and rear magnetic fields, poloidal magnetic field, bulk speed, and proton temperature, whereas the axial magnetic field, proton density, and sheath and ME durations do not exhibit statistically significant differences in their overall radial relationships between phases. These findings suggest that radial trends derived from mixed-phase samples should be interpreted with care, as they combine solar cycle and radial dependencies effects.

\end{abstract}


\section{Introduction}
\label{subsec:intro}
Coronal mass ejections (CMEs) undergo substantial evolution as they propagate through the heliosphere, which significantly influences the properties measured {\it in situ} \citep[see for example reviews by][]{Kilpua2017,Manchester2017,Zhang2021}. Their propagation is influenced, in part, by the evolving pressure balance between the CME and the solar wind \citep{Demoulin2009,Vrsnak2019, Lugaz2020}. As CMEs propagate away from the Sun, the decrease in ambient solar wind pressure reduces the confinement of the magnetically dominated region, known as magnetic ejecta (ME), allowing it to expand \citep{Klein1982,Demoulin2009,Gulisano2010}. This expansion causes the magnetic field strength and plasma density within the ME to decrease, while its temporal and spatial extent increases with heliocentric distance, as established by observational studies of CMEs over a range of heliocentric distances \citep{Bothmer1998,Wang2005,Leitner2007,Davies2021,Temmer2022,Zhuang2023}. In addition to expansion, interactions with the solar wind through drag, compression, and magnetic reconnection can further alter CME properties, including their propagation speed and magnetic structure, during propagation \citep{Zurbuchen2006,Kilpua2017,Janvier2019,Al-Haddad2025}.

These changes during heliospheric propagation have been quantified through observations of CMEs spanning a range of heliocentric distances. Early statistical analyses of CME observations at different heliocentric distances with Helios, Voyager and IMP data showed that their radial size increases approximately as $R^{0.8}$, where $R$ is the heliocentric distance, and that the plasma density within CMEs decreases with distance \citep{Bothmer1998} and confirmed that the CME densities decrease with distance faster than that of the solar wind. Subsequent studies have established broader radial trends, including decreases in magnetic field strength, proton temperature, and bulk speed, together with increases in the temporal and spatial extent of the ME \citep{Wang2005,Liu2005,Leitner2007,Gulisano2010,Winslow2015,Good2019,Davies2021,Temmer2022}. These studies provide the empirical basis for describing the average evolution of CMEs through the heliosphere. However, those radial relationships are obtained statistically by combining different events observed at different heliocentric distances, each event being observed by a single spacecraft. As a result, these relationships describe the overall radial trends across the events considered, without necessarily distinguishing how those trends may vary under different solar-cycle conditions. In other words, these relationships assume that all CMEs have on average the same trend, irrespective of their initiation mechanism and the phase of the solar cycle when they occur. Whether the radial evolution of CME properties differs between active and quiet phases of the solar cycle therefore remains an important question.

The conditions under which CMEs originate and propagate vary over the solar cycle and can contribute to variations in their observed properties. Statistical studies spanning different phases of the solar cycle have reported variations in CME occurrence rates, propagation speeds, magnetic field strength and plasma properties, \citep{Hundhausen1999,Richardson2003,Cremades2007,Vourlidas2010,Lamy2014,Kilpua2017}. More recently, \citet{Regnault2020} investigated the solar cycle dependence of CME profiles at 1~au using ACE observations, classifying events as quiet phase (QP) or active phase (AP) events when observed within $\pm 2$~years of a solar minimum or maximum, respectively. As expected, they found a substantially larger number of CMEs during active periods and showed that these events were faster than those observed during quiet periods. Active-period CMEs also exhibited broader distributions of magnetic and plasma parameters, with sheath magnetic field strength, proton temperature, and density extending toward higher values. Differences were also observed in the upstream solar wind conditions, which were faster and less dense during active periods.
These differences indicate a dependence of CME properties on the solar cycle conditions under which the events originate and propagate.

Building on these past works, \citet{Olufadi2026} examined the average radial evolution of the magnetic field components of CMEs, by analyzing all events in the minimum variance analysis (MVA) frame. This revealed that the toroidal and poloidal components of the magnetic field within the ME have a similar radial trend, approximately as $R^{-1.5}$. This study also showed that the ratio of the poloidal component of the magnetic field at the front to the rear of the ME has a dependence on radial distance, with the profile in the poloidal component becoming more asymmetric with radial distance.  However, that work, while looking at both the solar cycle dependence of CME properties and the radial dependence of the magnetic field components, did not attempt at separating these two effects.

In fact, CME propagation and expansion are influenced by their interactions with the surrounding solar wind, including the evolving pressure balance between the ME and the surrounding solar wind \citep{Liu2008,Lugaz2020}; consequently, the differences in CME magnetic field, speed, and plasma properties, together with changes in the ambient solar wind between AP and QP, may modify how CME properties evolve with heliocentric distance. 

The importance of separating radial and temporal effects has been demonstrated for the ambient solar wind. Using contemporaneous observations from multiple spacecraft, \citet{Hanneson2020} separated the heliocentric distance dependence of the interplanetary magnetic field from its temporal variation and showed that its amplitude varies with solar activity. This distinction is particularly important when observations obtained at different heliocentric distances also sample different phases of the solar cycle. If CME properties and their radial evolution depend on solar cycle phase, combining AP and QP events into a single radial fit may therefore mix spatial and solar cycle dependencies, yielding an average radial relationship that does not accurately represent the evolution of CMEs during either phase. Separating AP and QP events is thus necessary to determine whether previously reported radial trends represent a common CME evolution or combine distinct solar cycle-dependent behaviors.

Addressing this question has been limited in past studies by the availability of \textit{in situ} CME measurements spanning a sufficiently broad range of heliocentric distances, particularly in the inner heliosphere and for quiet phases of the solar cycle when there are fewer CMEs. Measurements from recent missions, including Parker Solar Probe (PSP) and Solar Orbiter, both of which launch during quiet phases of the solar cycle, together with observations from earlier heliospheric missions, now provide improved radial and temporal coverage of QP CMEs \citep[]{Moestl2026}. This expanded coverage enables the heliocentric evolution of AP and QP CMEs to be examined separately. Thus, this study tackles a central unresolved question of whether the AP--QP differences observed near 1~au are simply maintained during propagation or whether AP and QP CMEs evolve at different rates with heliocentric distance. 

The rest of the paper is organized as follows. Section~\ref{sec:Data_Method} describes the dataset and methodology. Sections~\ref{sec:BField_Varia} and \ref{sec:MVA_Varia} examine the magnetic field properties, while Section~\ref{sec:Plasma_Varia} investigates the plasma and expansion properties. Section~\ref{sec:CME_Duration} presents the CME durations, Section~\ref{sec:Discussion} discusses the results, and Section~\ref{sec:Summary} summarizes the main conclusions.

\section{Data and Method}
\label{sec:Data_Method}

\subsection{Data Set and Event Selection}
\label{subsec:Event_Selection}

This study is based on the HELIO4CAST Interplanetary Coronal Mass Ejection Catalog (ICMECAT), which contains \textit{in situ} observations of CMEs detected by multiple spacecraft throughout the heliosphere \citep{Moestl2020,Moestl2026}. The catalog provides manually identified boundaries of the sheath and ME, together with the corresponding magnetic field, plasma, spacecraft, and heliocentric distance information required for the present statistical analysis.

The present analysis includes CME observations obtained between January 1995 and September 2024 from \textit{Wind} \citep{Ogilvie1995,Acuna1995}, the Solar Terrestrial Relations Observatory Ahead (STEREO-A) and Behind (STEREO-B) \citep{Kaiser2008},  {Solar Orbiter} \citep{Muller2020}, Parker Solar Probe (PSP) \citep{Fox2016,Raouafi2023}, MErcury Surface, Space ENvironment, GEochemistry, and Ranging (MESSENGER) \citep{Solomon2007}, \textit{Venus Express}, and Juno \citep{Bolton2017,Connerney2017}, spanning heliocentric distances from approximately 0.24 to 2.20~au. \textit{Wind} and STEREO provide measurements around 1~au, while PSP and Solar Orbiter extend the sample into the innermost heliosphere. These observations are complemented by magnetic field measurements from MESSENGER and Venus Express at small heliocentric distances and by \textit{Juno} measurements beyond 1~au. Because the radial coverage of the AP and QP samples is not identical in all analyses, particularly where \textit{Juno} extends the AP observations beyond the radial range represented during QP, we used the full radial range available for each phase in the primary regression analyses. For quantities affected by this unequal coverage, we also repeated the AP--QP comparison over the radial range sampled by both phases. These common-range analyses provide a robustness check on whether the inferred AP--QP differences are sensitive to the extended radial coverage of one phase.

We separate the CME sample into active-phase (AP) and quiet-phase (QP) populations using the solar cycle classification introduced in \citet{Olufadi2026}, based on thresholds of the 13-month smoothed sunspot number. AP and QP intervals correspond to periods with smoothed sunspot numbers $\geq70$ and $\leq30$, respectively, while intermediate periods were excluded from the phase comparison. The AP and QP intervals represented within the January 1995--September 2024 observational period of the present study are listed in Table~\ref{tab:solar_cycle_phases}. We adopted the same event-selection and quality-control criteria used in the previous study to maintain consistency while extending the analysis to the heliocentric evolution of CMEs observed during the two solar cycle phases.

\begin{table}
\centering
\caption{Solar cycle phase intervals used for the AP--QP classification. AP and QP are defined by 13-month smoothed sunspot numbers of ${\rm SSN}\geq70$ and ${\rm SSN}\leq30$, respectively, following
\citet{Olufadi2026}. Intermediate periods are excluded. Only observations within the January 1995--September 2024 study period are analyzed.}

\label{tab:solar_cycle_phases}
\begin{tabular}{cc}
\hline
Phase & Interval \\
\hline
QP & 1995.27--1997.53 \\
QP & 2006.12--2010.72 \\
QP & 2016.87--2021.51 \\
AP & 1998.18--2004.35 \\
AP & 2011.38--2015.50 \\
AP & 2022.23--2026.84 \\
\hline
\end{tabular}
\end{table}

The HELIO4CAST catalog includes multipoint observations of some CMEs detected by different spacecraft. Following the treatment described in \citet{Olufadi2026}, these spacecraft crossings were retained as separate observations at their corresponding heliocentric distances. Multipoint observations constitute less than 10\% of the measurements and remain within the same solar cycle phase.

\subsection{Data Processing}
\label{subsec:Data_Processing}

For each CME event, we extracted the magnetic field and plasma measurements using the boundaries for the sheath and magnetic ejecta (ME) provided by the HELIO4CAST catalog. We used uniformly sampled 1-minute-resolution data whenever available. Invalid measurements, including instrument fill values, were excluded before calculating the event-wise quantities. Data validity was assessed separately for each parameter, such that invalid or missing measurements of one quantity did not require the removal of an otherwise usable event from the analysis of another quantity. 

We apply MVA to magnetic field components and evaluate the intermediate-to-minimum eigenvalue ratios. Following the selection criteria described in our previous study \citep{Olufadi2026}, events satisfying an intermediate-to-minimum eigenvalue-ratio threshold greater than 2 were selected, and their magnetic field vector component measurements were transformed into the MVA coordinate system, which was used to approximate the local ME coordinate system. In this coordinate system, the $B_j$ denotes the axial (toroidal) component and $B_k$ represents the MVA component perpendicular to the flux-rope axis associated with the poloidal field. For spacecraft trajectories with a finite impact parameter, the field perpendicular to the inferred flux-rope axis may contain contributions from both $B_i$ and $B_k$. We therefore also consider $B_{ik}=(B_i^2+B_k^2)^{1/2}$ as a robustness test of the radial evolution inferred from $|B_k|$ alone.

For the analysis of the front and rear magnetic fields, each ME interval was represented by 100 normalized points to provide a common relative position within events of different durations. We calculated the front and rear magnetic field strengths event-wise as the mean magnetic field over the first 10 and last 10 points, respectively, corresponding to the first and last 10\% of the normalized ME interval. To examine the relative contributions of the axial- and poloidal-associated magnetic field components, we defined the event-wise ratio as
\begin{equation}
\left(\frac{|B_j|}{|B_k|}\right)_m = \frac{\langle |B_j| \rangle_m}
{\langle |B_k| \rangle_m},
\end{equation}
where the angle brackets denote the mean absolute component strengths over the ME interval of event $m$. The ratios were subsequently averaged across events within each heliocentric distance bin.

For the plasma analysis, we considered the proton density ($N_{\rm p}$), bulk speed ($V_{\rm p}$), proton temperature ($T_{\rm p}$), expansion speed ($V_{\rm exp}$), and dimensionless expansion parameter ($\zeta$, see definition in Section~\ref{subsec:Expansion_Analysis})  using only valid measurements within the corresponding interval. We calculated the sheath and ME durations for each event as the time difference between their respective catalog-defined start and end boundaries, and the ME radial width was estimated from the product of the mean proton bulk speed within the ME and its duration.

\subsection{Event-wise Statistics and Radial Binning}

\label{subsec:Event-wise_Stat}

We first compute the CME properties individually for each event before constructing the radial distance statistics. For quantities represented by measurements over a complete event interval, we first calculated the arithmetic mean of the valid 1-minute measurements to obtain a single representative value for each event, and then averaged these event-wise values within each heliocentric distance bin to obtain the corresponding radial-bin mean. Thus, each event contributes one value to the bin statistics, irrespective of its duration or the number of underlying 1-minute measurements. This two-stage averaging prevents longer-duration events, which contain a larger number of measurements, from receiving greater statistical weight.

Within the inner heliosphere, the AP events were grouped into 15 contiguous radial bins of uniform width 0.06~au, with bin edges defined by $r_i=0.24+0.06i$~au ($i=0,1,\ldots,15$), corresponding to intervals from 0.24--0.30~au to 1.08--1.14~au. For the magnetic field analysis, sufficient AP and QP measurements were available to construct the radial profiles without requiring a separate wider-binning treatment for the QP events. For the plasma parameters, however, fewer QP measurements were available, and the QP observations were therefore grouped into six radial bins represented at median distances of 0.38, 0.65, 0.86, 0.96, 1.02, and 1.068~au to maintain sufficient event statistics across the sampled radial range. Beyond 1~au, the Juno observations were grouped into radial bins of width 0.24~au, extending the heliocentric distance coverage of the dataset to 2.20~au. To reduce the influence of sparsely populated bins on the statistical analysis, only bins containing at least four valid events were included in the radial fits and statistical comparisons. Bins with fewer than four events were retained in the event-distribution heatmap for completeness but excluded from these analyses.

\begin{figure}[t]
\centering
\includegraphics[width=\columnwidth]{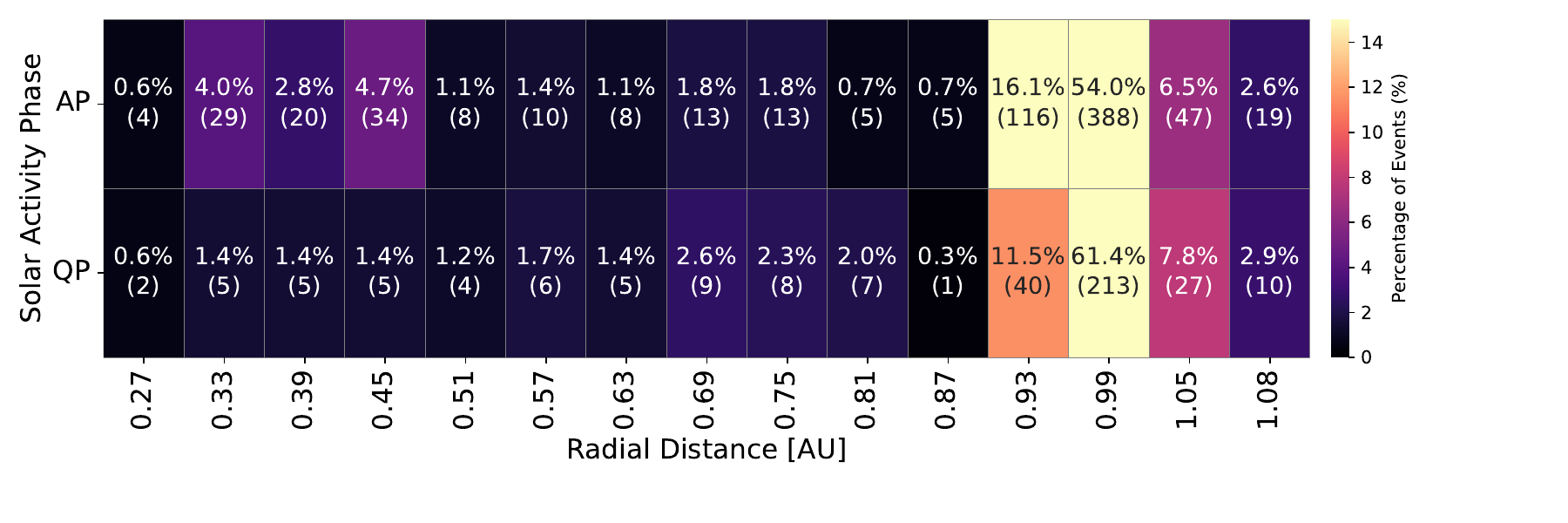}
\caption{Radial distribution of CME events (magnetic field measurements) during Active Phase (AP) and Quiet Phase (QP) intervals. Events are grouped into 0.06~au bins, with each cell showing the percentage relative to the total events in its respective phase and the corresponding event count in parentheses. The color scale represents percentages, highlighting variations in observational coverage and sparsely populated bins.}
\label{fig:Event_Heatmap}
\end{figure}

Figure~\ref{fig:Event_Heatmap} shows the distribution of CME observations with heliocentric distance for the AP and QP samples. The radial sampling is nonuniform for both phases, with the largest concentration of observations occurring near 1~au. Of the 719 AP and 347 QP observations, 54.0\% and 61.4\%, respectively, are represented in the 0.96--1.02~au radial bin. More than 75\% of the observations in each phase occur within 0.90--1.08~au, with substantially smaller fractions at other heliocentric distances. 

The concentration around 1~au reflects the greater availability of long-term CME observations near 1~au, while measurements at smaller heliocentric distances provide the additional radial coverage required for the present analysis. The figure also shows that AP and QP observations span the sampled heliocentric distance range, although not all bins satisfy the minimum-event criterion required for the radial analysis.

Unless otherwise stated, the radial profiles presented throughout this work correspond to these bin-averaged event-wise quantities. We characterized their heliocentric dependence using a power-law relation of the form $Y(R) = Y_0 R^{\alpha},$ where $Y$ represents the CME property, $R$ is the heliocentric distance in au, $Y_0$ is the fitted normalization, and $\alpha$ is the radial power-law exponent. For the velocity parameters ($V_{\rm p}$ and $V_{\rm exp}$) and the dimensionless expansion parameter ($\zeta$), the power-law relation was used as an empirical description of their radial dependence rather than as a prescribed physical model. We fitted the power-law relationships to the binned values separately for the AP and QP populations using the RANdom SAmple Consensus (RANSAC) algorithm \citep{Fischler1981}. Uncertainties in the fitted parameters were estimated through bootstrap resampling. The statistical framework used to determine whether the resulting AP and QP radial relationships differ significantly is described in Section~\ref{subsec:Stat_AP_QP}.

\subsection{Width and Expansion Analysis}
\label{subsec:width_expansion_method}

For events with available proton bulk-speed measurements, the radial width of each ME was estimated from the product of its event-wise mean proton bulk speed and ME duration, following the approach used in previous ICME and magnetic cloud studies \citep{Liu2005,Liu2006,Gulisano2010}:

\begin{equation}W_{\rm ME} = \langle V_{\rm p}\rangle_{\rm ME}\Delta t_{\rm ME},
\end{equation}

where $\langle V_{\rm p}\rangle_{\rm ME}$ is the event-wise mean proton bulk speed measured within the ME and $\Delta t_{\rm ME}$ is the duration between the catalog-defined ME start and end times. The resulting width provides an estimate of the radial extent of the ME along the spacecraft crossing. Widths were calculated individually for each event before computing the mean and standard deviation within each heliocentric distance bin. Only events with available valid proton speed measurements were included in the width analysis.

\subsection{Expansion Analysis}
\label{subsec:Expansion_Analysis}

Two complementary measures of CME expansion were considered. The first is the local expansion speed,

\begin{equation}
V_{\rm exp}=\frac{V_{\rm front}-V_{\rm rear}}{2}  
\end{equation}

where $V_{\rm front}$ and $V_{\rm rear}$ are the plasma bulk speeds at the front and rear of the ME calculated over the first and last 10\% datapoints, respectively. This quantity characterizes the local expansion inferred from the velocity difference across an individual ME. The expansion speed was calculated separately for each event before the event-wise values were grouped by heliocentric distance bin.

Because the measured expansion speed depends on the propagation properties and radial extent of the ME, we also calculated the dimensionless expansion parameter $\eta$, adopting the formulation used in previous CME expansion studies \citep{Demoulin2009,Gulisano2010,Lugaz2020}. For each event,

\begin{equation}
\zeta=\frac{D}{V_c^2}\frac{\Delta V}{\Delta t}
     =\frac{2D V_{\rm exp}}{V_c^2\Delta t},
\end{equation}

where $D$ is the heliocentric distance of the observation, $V_c$ is the representative central speed of the ME, $\Delta t$ is the ME duration, and $\Delta V=V_{\rm front}-V_{\rm rear}$. Equivalently, using the estimated radial width $S=V_c\Delta t$,

\begin{equation}
\zeta=\frac{D}{S}\frac{2V_{\rm exp}}{V_c}   
\end{equation}

The dimensionless expansion parameter $\zeta$ thus describes the local radial expansion in relation to the ME propagation speed, radial width, and heliocentric distance.

\subsection{Statistical Comparison of AP and QP Radial Evolution}
\label{subsec:Stat_AP_QP}

We first used RANSAC regression to fit separate power-law relationships for AP and QP while reducing the influence of outliers, as described above. The fitted exponents describe the radial dependence of each property during AP and QP, while the normalization coefficients represent the amplitudes of the fitted relationships. Since differences between the independently fitted AP and QP parameters alone do not establish whether their radial relationships are statistically distinct, we performed two additional statistical tests using a combined ordinary least-squares (OLS) regression model in log--log space.

\begin{equation}
\ln Y = \beta_0 + \beta_1 \ln R + \beta_2 P + \beta_3(P\ln R) + \epsilon,
\end{equation}

where $Y$ is the CME property, $R$ is the heliocentric distance in au, $P$ identifies the solar cycle phase ($P=0$ for QP and $P=1$ for AP), and $\epsilon$ is the residual term. Here, $\beta_1$ represents the OLS QP radial slope, while $\beta_1+\beta_3$ represents the OLS AP radial slope. The interaction term $\beta_3(P\ln R)$ accounts for differences in the AP and QP radial slopes, with its coefficient $\beta_3$ quantifying the slope difference, while $\beta_2$ represents the difference between their fitted logarithmic normalizations at 1~au. The first test evaluates the null hypothesis $\beta_3=0$ to assess the statistical significance of the slope difference \citep{Darrow1982,Leppink2018}. The second test, a joint $F$-test, evaluates the null hypothesis $\beta_2=\beta_3=0$ by comparing the full model with a reduced model representing a common radial relationship for both phases \citep{Kutner2005}. A significance threshold of $p<0.05$ is adopted for both tests. The reported $p$-values are obtained from the combined OLS regression model rather than directly from the independently fitted RANSAC parameters.

These statistical comparisons were applied to the temporal, magnetic, plasma, and expansion properties of AP and QP CMEs to determine which properties exhibit statistically significant differences in their radial relationships between solar cycle phases.

\section{Radial Evolution of the Magnetic Field Properties}
\label{sec:BField_Varia}

\subsection{Magnetic Field Strength}
\label{subsec:BME_Varia}

We first examine the radial evolution of the mean magnetic field strength within the ME to determine whether its dependence on heliocentric distance differs between AP and QP before examining the front and rear magnetic fields and the individual magnetic field components.

\begin{figure}[t]
    \centering
    \includegraphics[width=\columnwidth]{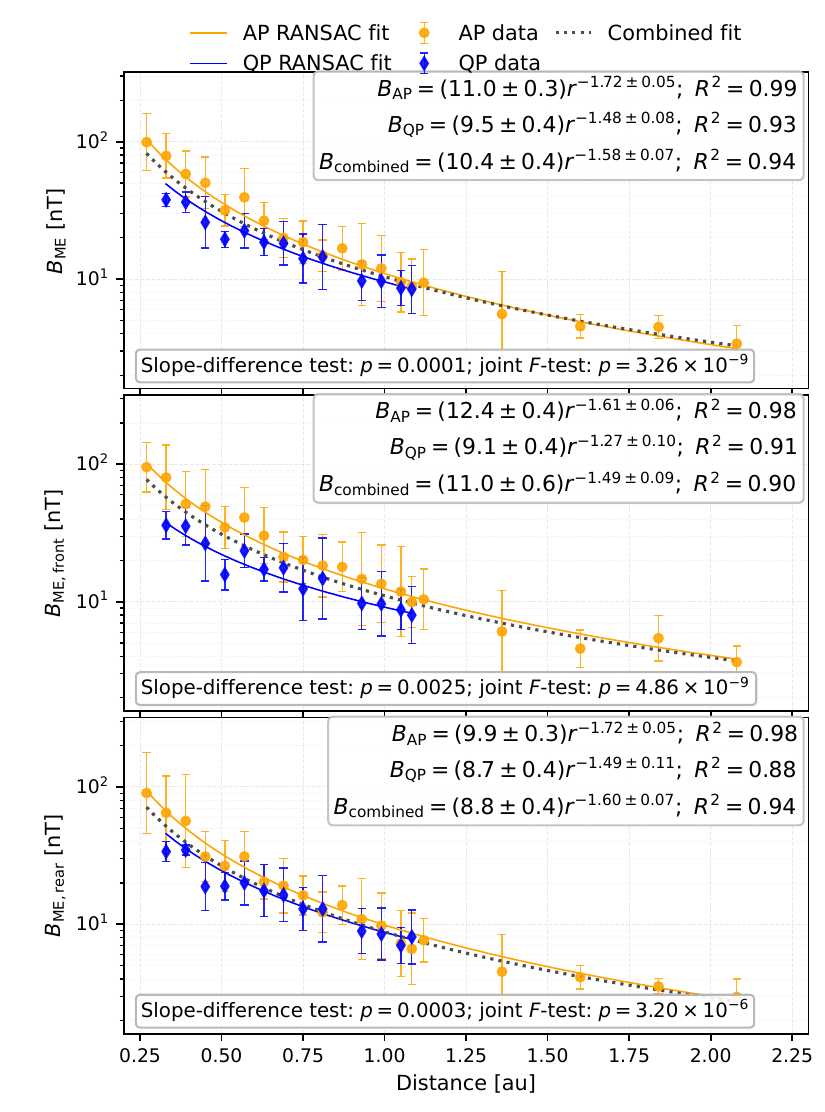}
    \caption{Radial evolution of the mean magnetic field strength within the ME ($B_{\rm ME}$), at the ME front ($B_{\rm ME,front}$), and at the ME rear ($B_{\rm ME,rear}$), shown from top to bottom, respectively, for AP and QP CMEs. Orange circles and blue diamonds represent the bin-averaged values for AP and QP CMEs, respectively, with the corresponding solid lines showing their power-law fits. The error bars represent the $1\sigma$ dispersion of the event distribution within each heliocentric distance bin, converted to logarithmic space using $\Delta\ln B\approx\sigma_B/B$. The AP and QP power-law fits are obtained by fitting $\ln(B)$ versus $\ln(r)$ using a RANSAC linear regressor. The gray dotted line represents a common fit to the AP and QP data.} 
    \label{fig:Bmag}
\end{figure}

The top panel of Figure~\ref{fig:Bmag} shows the radial evolution of the mean magnetic field strength within the ME for the AP and QP populations. 
The magnetic field strength decreases with heliocentric distance during both phases, with AP CMEs exhibiting stronger magnetic fields than QP CMEs over the radial range sampled by both phases. The phase-separated radial dependencies are 
\begin{equation}
B_{\rm ME,AP}=(11.0\pm0.3)\,r^{-1.72\pm0.05}
\label{B_ME_AP}
\end{equation}
\begin{equation}
B_{\rm ME,QP}=(9.5\pm1.4)\,r^{-1.48\pm0.08}
\label{B_ME_QP}
\end{equation}
for AP and QP, respectively. The slope difference test is significant ($p=0.0001$), while the joint $F$-test ($p=3.3\times10^{-9}$) rejects a common radial relationship between the AP and QP phases.

The radial coverage of the two samples is not identical: \textit{Juno} measurements beyond approximately 1~au are available only for AP. These measurements extend the AP radial baseline to about 2.2~au, whereas the QP measurements extend to approximately 1.1~au. Accordingly, Equations~(\ref{B_ME_AP}) and (\ref{B_ME_QP}) are derived using the full radial coverage of their respective samples, while direct comparisons are interpreted over the overlapping radial range. To assess the influence of this unequal coverage, we also fit the two populations over their common heliocentric-distance range, omitting the five additional AP bins from \textit{Juno} and retaining only bins that satisfy the minimum four-event criterion described in Section~\ref{subsec:Event-wise_Stat}. The resulting common-range fits yield exponents of $-1.74\pm0.07$ for AP and $-1.50\pm0.16$ for QP, which are similar to those obtained from the full-range analysis $-1.72\pm0.05$ for AP and $-1.49\pm0.14$ for QP. The slope difference remaining significant ($p=0.011$). The joint $F$-test likewise rejects a common radial relationship ($p=4.3\times10^{-4}$). The close agreement between the restricted- and full-range results shows that the AP--QP difference is not introduced by the additional AP measurements beyond 1~au. Thus, the decrease of the mean ME magnetic field with heliocentric distance shows a statistically significant dependence on solar cycle phase.

Table~\ref{tab:magnetic_radial_values_short} presents the bin-averaged ME magnetic field strengths ($B_{\rm ME}$, $B_{\rm ME,front}$, and $B_{\rm ME,rear}$) and MVA-derived axial and poloidal magnetic field components ($\langle |B_j| \rangle$ and $\langle |B_k| \rangle$) for AP and QP CMEs in the first five populated radial bins. The complete measurements across the 15 radial bins spanning 0.24--1.14~au, including the additional AP measurements from Juno extending to 2.2~au, are available in the machine-readable version of Table~\ref{tab:magnetic_radial_values_short}. Furthermore, the AP CMEs exhibit stronger mean ME magnetic fields than QP CMEs at comparable heliocentric distances within 1~au, as shown in Figure~\ref{fig:Bmag} and Table~\ref{tab:magnetic_radial_values_short}.

\begingroup
\squeezetable
\begin{table*}
\centering

\caption{\label{tab:magnetic_radial_values_short}
Mean magnetic field strengths and MVA magnetic field components for active phase (AP) and quiet phase (QP) CMEs across heliocentric distance bins. The first five populated radial bins are shown.}

\setlength{\tabcolsep}{5pt}
\normalsize

\begin{tabular}{lcccccccccccc}
\toprule
Bin &
Mid-bin &
$r_{\mathrm{range}}$ (au) &
\multicolumn{2}{c}{$B_{\mathrm{ME}}$ (nT)} &
\multicolumn{2}{c}{$B_{\mathrm{ME,front}}$ (nT)} &
\multicolumn{2}{c}{$B_{\mathrm{ME,rear}}$ (nT)} &
\multicolumn{2}{c}{$\langle |B_j| \rangle$ (nT)} &
\multicolumn{2}{c}{$\langle |B_k| \rangle$ (nT)} \\
\cline{4-5}
\cline{6-7}
\cline{8-9}
\cline{10-11}
\cline{12-13}
 &
 &
 &
AP &
QP &
AP &
QP &
AP &
QP &
AP &
QP &
AP &
QP \\
\hline

5 & 0.27 & 0.24--0.30 & 99.3 & 67.2 & 95.2 & 55.3 & 90.2 & 74.0 & 61.0 & 43.9 & 47.2 & 34.2 \\
6 & 0.33 & 0.30--0.36 & 78.9 & 37.8 & 80.2 & 36.0 & 64.7 & 33.8 & 32.7 & 22.6 & 48.0 & 18.9 \\
7 & 0.39 & 0.36--0.42 & 58.2 & 36.3 & 51.3 & 35.4 & 56.5 & 34.7 & 25.8 & 28.8 & 34.3 & 13.1 \\
8 & 0.45 & 0.42--0.48 & 50.2 & 25.9 & 49.1 & 26.5 & 31.1 & 18.8 & 24.9 & 17.0 & 25.7 & 14.2 \\
9 & 0.51 & 0.48--0.54 & 31.6 & 19.5 & 34.7 & 15.8 & 26.6 & 18.9 & 14.1 & 12.2 & 15.5 & 11.0 \\

\bottomrule
\end{tabular}

\vspace{2pt}
\parbox{\textwidth}{\footnotesize
\textit{Note.} This table is published in its entirety in machine-readable format. A portion is shown here for guidance regarding its form and content. Bins 1--4 (0.00--0.24~au) contain no events and are omitted. The complete table includes Juno measurements extending to 2.2~au, which contribute AP events only; the corresponding QP entries are unavailable.}

\end{table*}
\endgroup

To examine whether the phase-dependent radial evolution of $B_{\rm ME}$ could simply reflect corresponding differences in the ambient interplanetary magnetic field (IMF), we also examined the radial evolution of the magnetic field during the pre-ME interval preceding each event (Appendix~\ref{app:preSW_B}). Our previous study showed that the mean pre-ME IMF is higher during AP than QP \citep{Olufadi2026}, demonstrating that solar cycle differences are already present in the upstream magnetic environment. The present radial analysis extends this comparison across heliocentric distance. Although the pre-ME IMF remains systematically different between the two populations, the AP and QP radial slopes for the IMF are not statistically distinguishable ($p=0.134$).  
Thus, the significant phase dependence in the radial decay of $B_{\rm ME}$ cannot be explained simply by an equivalent phase dependence in the radial scaling of the upstream IMF.

The measured radial dependencies are consistent with previous statistical studies, which have generally found CME magnetic field strengths to decrease with distance with power-law exponents of approximately $-1.5$ to $-2$ \citep{Bothmer1998, Wang2005,Leitner2007,Winslow2015,Davies2021}. More recently, \citet{Moestl2026} analyzed the updated ICMECAT database and obtained a mean magnetic obstacle field scaling of $B_{\rm MO}=(10.72\pm0.58)\,r^{-1.57\pm0.02}$ over 0.07--5.4~au. Their log--log regression restricted to the inner heliosphere ($r<1.02$~au) yielded a similar exponent of $-1.58\pm0.03$. When the AP and QP events in the present study are considered together, the resulting radial dependence of the mean ME magnetic field strength, represented by the common fit in the top panel of Figure~\ref{fig:Bmag}, is approximately
\begin{equation}
B_{\rm ME}=10.4\,r^{-1.58}
\end{equation}
which lies within the range of these earlier population-averaged estimates. The phase-separated analysis, however, shows that this combined scaling does not represent either solar cycle population: the AP field decreases as $r^{-1.72}$, whereas the QP field decreases more slowly as $r^{-1.48}$. The OLS-based slope difference test further confirms that combining events from different solar cycle phases can obscure statistically significant differences in their radial evolution. This solar cycle dependence may also contribute to the variation in magnetic field exponents reported among previous studies, alongside differences in event selection, radial coverage, and fitting methodology.

An important feature of these results is that the initially larger magnetic field strength of AP CMEs is accompanied by a steeper radial decay. Consequently, the difference in magnetic field strength between the AP and QP phases becomes progressively smaller with increasing heliocentric distance, showing that the solar cycle-dependent magnetic properties observed closer to the Sun are not simply preserved during propagation. This behavior provides evidence that solar cycle variability affects not only the magnetic state of CMEs at a given heliocentric distance, as found near 1~au in our previous study \citep{Olufadi2026}, but also the rate at which their magnetic properties evolve with distance. A similar discussion was made in \citet{Lugaz2020}, where it was hypothesized that MEs with stronger magnetic fields in the upper corona expand faster than those with initially weaker magnetic fields. The result is that at 1~au, MEs with initially different magnetic field strengths have similar field magnitudes. 

The mean magnetic field strength alone does not establish which part of the ME is responsible for the different AP and QP radial dependencies. In particular, expansion and interaction with the surrounding solar wind need not affect the magnetic structure uniformly across the ME, and the axial and poloidal magnetic field components need not evolve at the same rate. We therefore examine the spatial and internal magnetic evolution separately in the following subsections, first by considering the magnetic field near the front and rear of the ME and subsequently the MVA-derived axial and poloidal components.

\subsection{Front and Rear Magnetic Field}
\label{subsec:Bfront_Rear}

The corresponding bin-averaged front and rear magnetic field strengths for AP and QP CMEs are reported in Table~\ref{tab:magnetic_radial_values_short} and shown in the middle and bottom panels of Figure~\ref{fig:Bmag}, respectively. Both regions show an overall decrease in magnetic field strength with heliocentric distance, although the individual radial bins exhibit some variability about the general trend.

For the magnetic field at the front of the ME, shown in the middle panel of Figure~\ref{fig:Bmag}, the radial dependencies are
\begin{equation}
B_{\rm front,AP}=(12.4\pm0.4)\,r^{-1.61\pm0.06}
\end{equation}
\begin{equation}
B_{\rm front,QP}=(9.1\pm0.4)\,r^{-1.27\pm0.10} 
\end{equation}

for AP and QP respectively. The AP--QP slope difference test is significant ($p=0.0025$), while the joint $F$-test rejects a common radial relationship ($p=4.9\times10^{-9}$). For the  magnetic field at the rear as shown  in the bottom panel of Figure~\ref{fig:Bmag}, the corresponding relationships are
\begin{equation}
B_{\rm rear,AP}=(9.9\pm0.3)\,r^{-1.72\pm0.05}
\end{equation}
\begin{equation}
B_{\rm rear,QP}=(8.7\pm0.4)\,r^{-1.49\pm0.11}  
\end{equation}

for AP and QP respectively. The AP--QP slope difference is also significant at the rear ($p=0.0003$), and the joint $F$-test rejects a common radial relationship ($p=3.2\times10^{-6}$). As in the mean-field analysis, the common-range analysis of the front and rear magnetic fields shows that the AP--QP differences persist when the additional AP bins provided by \textit{Juno} are excluded.

In addition to the phase dependence, $B_{\rm Front}$ and $B_{\rm rear}$ show a clear asymmetry, with $B_{\rm Front}$ being stronger than $B_{\rm rear}$, consistent with previous superposed-epoch studies \citep{MasiasMeza2016,Janvier2019}. This asymmetry can be partly attributed to ME expansion, as the magnetic field weakens during spacecraft passage, resulting in a weaker field measured near the rear than near the front \citep{Farrugia1993,Regnault2024}. However, expansion alone may not fully explain the observed asymmetry, because the front and rear regions can evolve differently during propagation and may also be affected by interactions with the surrounding solar wind \citep{Farrugia1993,Yu2024}. Our results show that this front-to-rear asymmetry is present during both AP and QP, while the magnetic field strengths at the front and rear exhibit different radial trends between the two phases. Furthermore, the steeper radial decrease of the rear magnetic field compared with the front during AP and QP suggests that the front-to-rear asymmetry may become more pronounced with increasing heliocentric distance, potentially reflecting differences in the radial evolution of the front and rear regions of the ME.

\section{Radial Evolution of Minimum Variance Analysis Magnetic Field Components}
\label{sec:MVA_Varia}

Using MVA, we investigate the axial ($|B_j|$) and poloidal-associated ($|B_k|$) components separately to determine whether their radial evolution differs between AP and QP CMEs. The interpretation of $|B_k|$ as a proxy for poloidal field could be considered appropriate for spacecrafts crossing with small impact parameters, where the contribution of $|B_i|$ is negligible.

\subsection{Axial Magnetic Field}
\label{subsec:Bj_Varia}

\begin{figure}[t]
\centering
\includegraphics[width=\columnwidth]{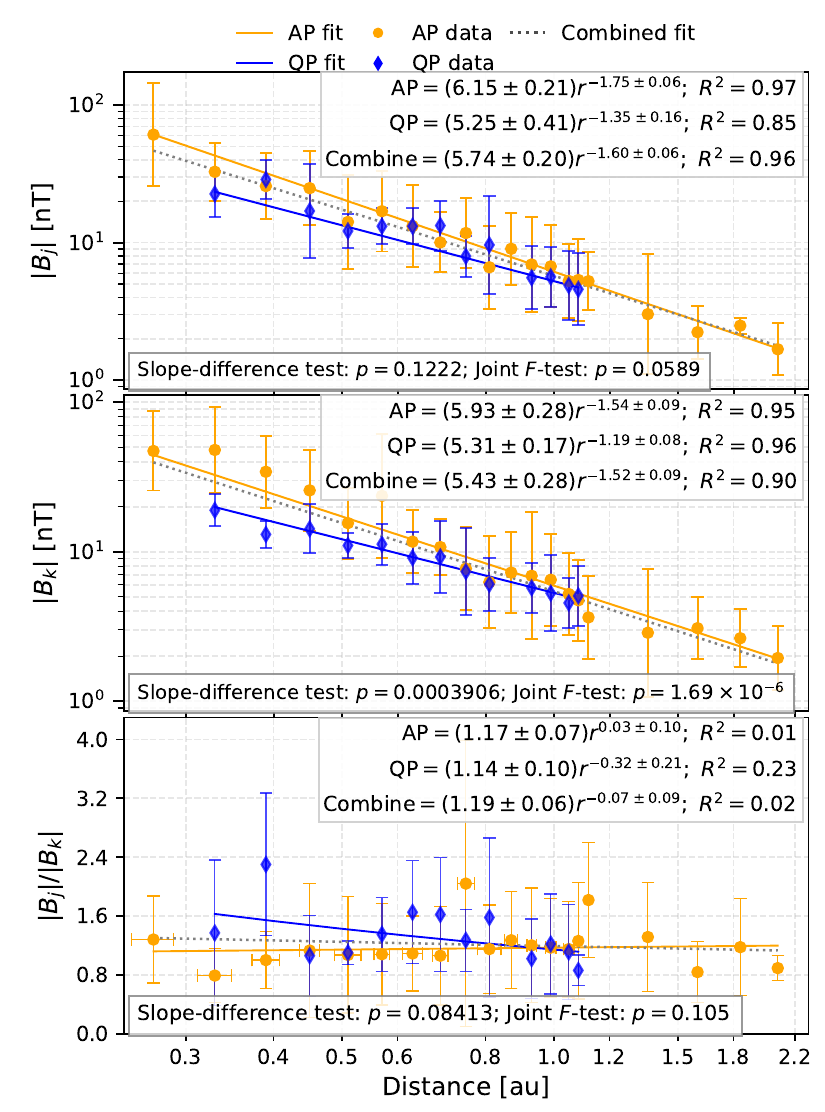}
\caption{Radial evolution of the mean axial magnetic field component ($|B_j|$), the mean poloidal magnetic field component ($|B_k|$), and their ratio ($|B_j|/|B_k|$), shown from top to bottom, respectively, for AP and QP CMEs. Orange circles and blue diamonds represent the bin-averaged values for AP and QP CMEs, respectively. The error bars, their propagation, and the fitting procedures follow the conventions of Figure~\ref{fig:Bmag}. Solid lines show the phase-separated fits, while the gray dotted lines represent the corresponding common fits to the AP and QP data.}
\label{fig:Bj}
\end{figure}

We first examine the axial magnetic field component, $|B_j|$, which represents the magnetic field directed along the flux-rope axis. The top panel of Figure~\ref{fig:Bj}  shows the radial evolution of the mean $|B_j|$ for AP and QP CMEs.

The axial magnetic field decreases with heliocentric distance during both AP and QP. Over the full radial range available for each phase, the fitted relationships are
\begin{equation}
|B_{\rm j,AP}|=(6.2\pm0.2)\,r^{-1.75\pm0.06}
\end{equation}
\begin{equation}
|B_{\rm j,QP}|=(5.3\pm0.4)\,r^{-1.35\pm0.16}
\end{equation}
for AP and QP, respectively. The slope difference test does not establish a significant difference between the AP and QP slopes ($p=0.122$), and the joint $F$-test ($p=0.0589$) does not reject a common radial relationship. Although the fitted AP exponent is somewhat steeper than the QP exponent, the difference is not statistically significant.  The common-range analysis over 0.24--1.1~au confirms that this result remains unchanged.

\subsection{Poloidal Magnetic Field}
\label{subsec:Bk_Varia}

The middle panel of Figure~\ref{fig:Bj} shows the corresponding radial evolution of $|B_k|$ in AP and QP. Like the axial component, $|B_k|$ decreases with heliocentric distance during both AP and QP. In contrast to $|B_j|$, however, its radial evolution differs significantly between the two solar cycle phases. Over the full radial range of each phase, the fitted relationships are
\begin{equation}
|B_{\rm k,AP}|=(5.9\pm0.3)\,r^{-1.54\pm0.09} 
\end{equation}
\begin{equation}
|B_{\rm k,QP}|=(5.3\pm0.2)\,r^{-1.19\pm0.08} 
\end{equation}
for AP and QP, respectively. The slope difference test is significant ($p=0.0004$), while the joint $F$-test rejects a common radial relationship ($p=1.69\times10^{-6}$). Thus, $|B_k|$ decreases more rapidly with heliocentric distance during AP than during QP.
We also performed the analysis over the common radial range of AP and QP and confirmed that the phase dependence of the radial evolution of $|B_k|$ is not introduced by the additional AP measurements beyond the common radial range.

Because $B_k$ alone may not capture the full magnetic field perpendicular to the inferred flux-rope axis for spacecraft crossings with a finite impact parameter, we tested the robustness of this result using $B_{ik}=(B_i^2+B_k^2)^{1/2}$. Over the radial range sampled by both phases, the fitted relationships are $B_{ik,AP}=(7.8\pm0.5)r^{-1.82\pm0.11}$ for AP and $B_{ik,QP}=(6.4\pm0.2)r^{-1.17\pm0.05}$ for QP. The AP--QP slope difference ($p=5.65\times10^{-5}$) remains significant with  the phase-dependent radial evolution obtained from $|B_k|$. The same conclusion is obtained when the extended AP radial range is included (Appendix~\ref{app:Bik}). Thus, the stronger radial decrease during AP is not sensitive to whether the poloidal-associated MVA component $|B_k|$ is considered alone or together with $B_i$.

The stronger radial decrease of $|B_k|$ during AP may also contribute to the faster radial decrease of $B_{\rm ME}$ found for AP CMEs. Although both $|B_j|$ and $|B_k|$ exhibit steeper fitted radial decreases during AP than QP, the AP--QP slope difference is statistically significant only for $|B_k|$. The persistence of the significant phase dependence when $B_i$ is included through $B_{ik}$ further supports the contribution of the perpendicular magnetic field components to the solar cycle dependence of $B_{\rm ME}$, while a contribution from $|B_j|$ cannot be ruled out.

\subsection{Ratio of Axial to Poloidal Field}
\label{subsec:Bj_Bk_Varia}

To further examine the relative evolution of the axial and poloidal-associated magnetic field components, we consider the ratio $|B_j|/|B_k|$. Bottom panel of Figure~\ref{fig:Bj} shows this variation with distance during AP and QP.

The fitted radial trends show a nearly constant
$|B_j|/|B_k|$ during AP, with an exponent of
$0.03\pm0.10$, and a nominal decrease during QP,
with an exponent of $-0.32\pm0.21$. Despite these opposite trends, the slope difference test does not indicate a statistically significant difference between the AP and QP slopes ($p=0.084$), and the joint $F$-test ($p=0.105$) does not reject a common radial relationship.

\section{Radial Evolution of Plasma Properties}
\label{sec:Plasma_Varia}

We now extend the analysis to the plasma properties. In this section, we examine the radial evolution of the proton density ($N_{\rm p}$), bulk speed ($V_{\rm p}$), local expansion speed ($V_{\rm exp}$), and the dimensionless expansion parameter ($\zeta$).

\subsection{Plasma Density}
\label{subsec:Np_Varia}
 
\begin{figure}
    \centering
    \includegraphics[width=\columnwidth]{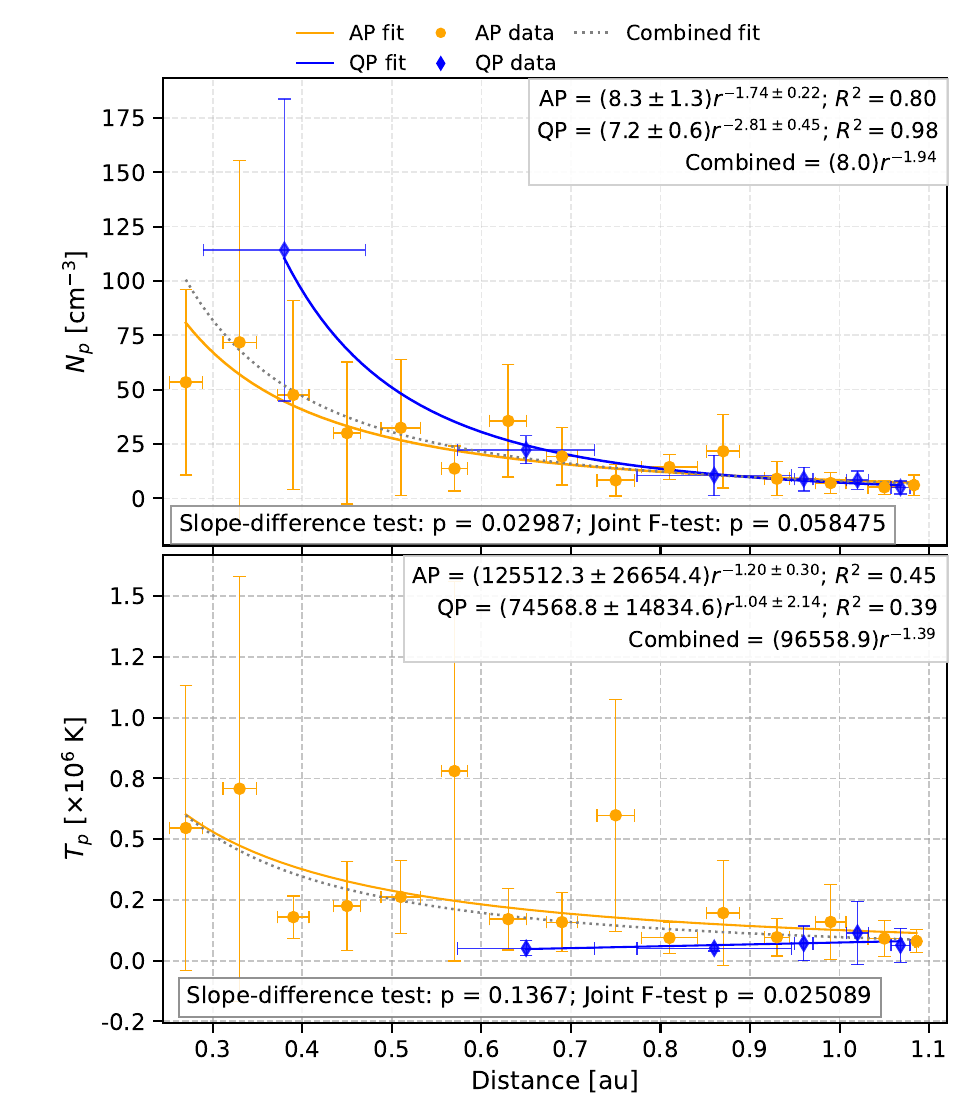}
    \caption{Radial evolution of the mean proton density, $N_{\rm p}$ (top panel), and proton temperature, $T_{\rm p}$ (bottom panel), for AP and QP CMEs. AP CMEs are shown as orange circles and QP CMEs as blue diamonds, with error bars indicating the corresponding uncertainties. The solid lines show the power-law fits for AP and QP, while the dotted line shows the fit to the combined sample.}
    \label{fig:Np_Tp}
\end{figure}

The top panel of Figure~\ref{fig:Np_Tp} shows the mean proton density, $N_{\rm p}$, as a function of heliocentric distance for CMEs observed during AP and QP.
The $N_{\rm p}$ decreases with increasing heliocentric distance during both AP and QP, although the fitted radial decrease is shallower during AP and the relationships are 
\begin{equation}
N_{\rm p,AP}=(8.3\pm1.3)\,r^{-1.74\pm0.22}
\end{equation} 
\begin{equation}
N_{\rm p,QP}=(7.2\pm0.6)\,r^{-2.81\pm0.45}
\end{equation}
for AP and QP, respectively. The slope difference test indicates a significant difference between the AP and QP slopes ($\beta_{3}=1.08$, $p=0.030$), whereas the joint $F$-test does not reject a common radial relationship at the 5\% significance level ($p=0.0585$). Thus, the slope comparison provides evidence that $N_{\rm p}$ decreases more rapidly with heliocentric distance during QP than during AP, although the joint test provides weaker evidence for an overall difference between the two relationships.
 
Previous studies have found CME $N_{\rm p}$ to decrease approximately as $r^{-2.3}$--$r^{-2.4}$ \citep{Liu2005,Wang2005,Leitner2007,Temmer2022}. Our combined fit yields a somewhat shallower radial dependence of $r^{-1.94}$, which may reflect differences in radial coverage, event selection, or fitting methodology.

The initially higher QP densities and their steeper radial decrease result in comparable AP and QP densities near 1 au. Differences in CME expansion, including lateral expansion, may contribute to this behavior \citep{Temmer2021,Temmer2022}, although $N_{\rm p}$ alone cannot constrain the underlying expansion processes. These findings suggest that CME density evolution may depend on solar cycle phase, extending previous radial-density studies. We next examine whether the radial evolution of the plasma density is accompanied by corresponding changes in the thermal state of the ME.

\subsection{Proton Temperature}
\label{subsec:Tp_radial}

As the ME expands, its plasma is expected to cool through adiabatic expansion. However, previous studies have shown that the observed temperature evolution can deviate from this expectation, suggesting that additional heating may occur during propagation \citep{Liu2005,Liu2006,Temmer2022}. 
The bottom of Figure~\ref{fig:Np_Tp} shows the radial variation of the mean $T_{\rm p}$ for AP and QP CMEs.
The AP CME exhibits an overall decrease in $T_{\rm p}$ with heliocentric distance, but the QP measurements are generally lower and show a weaker constrained radial variation but the data is relatively sparse. The fitted relationships are
\begin{equation}
T_{\rm p,AP}=(1.26\pm0.27)\times10^{5}\,r^{-1.20\pm0.30}
\end{equation}
\begin{equation}
T_{\rm p,QP}=(0.75\pm0.15)\times10^{5}\,r^{1.04\pm2.14},  
\end{equation}
with $R^{2}=0.45$ and $0.39$ for AP and QP, respectively. The positive QP exponent has an uncertainty larger than its estimated value, making the apparent increase in $T_{\rm p}$ with distance uncertain. Although the AP and QP exponents have opposite signs, their slopes are not significantly different ($p=0.137$).
The joint F-test favors separate AP and QP relationships over a single common relationship ($p=0.025$). Since the slope difference is not significant, this result should not be interpreted as evidence for different radial slopes alone. Rather, it indicates that allowing separate relationships for AP and QP provides a better overall description of the measurements than a single common relationship.

The decrease in $T_{\rm p}$ during AP is consistent with the outward cooling reported in previous statistical studies, although the magnitude of the radial dependence differs. \citet{Liu2005} obtained $T_{\rm p}\propto r^{-0.32\pm0.06}$ for ICMEs observed between 0.3 and 5.4~au, while \citet{Wang2005} found a steeper dependence of approximately $T_{\rm p}\propto r^{-0.74}$ over the same radial range. The AP exponent obtained here, $-1.20\pm0.30$ therefore indicates a stronger radial decrease than either of these earlier results, but is closer to the scaling reported by \citet{Wang2005}. The difference in magnitude should be interpreted with caution because the earlier studies covered a substantially broader radial range and analyzed CMEs (both the sheath and the ME), whereas the present analysis is restricted to the ME and separates the observations according to solar cycle phase. In contrast, the QP exponent is uncertain to determine whether QP CMEs follow the outward temperature decrease reported in these earlier studies.

\subsection{Bulk Speed}
\label{subsec:Vp_Varia}

\begin{figure}
    \centering
    \includegraphics[width=\columnwidth]{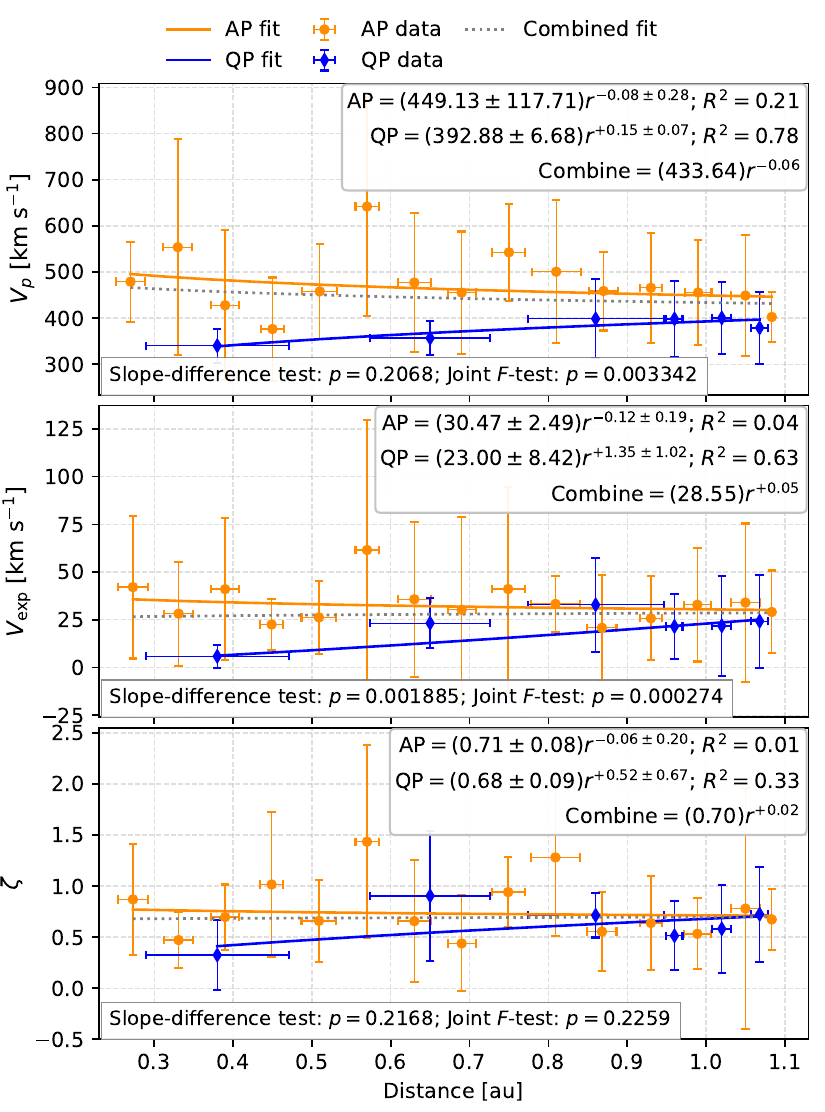}
    \caption{Radial evolution of the mean bulk speed, $V_{\rm p}$ (top panel), expansion speed, $V_{\rm exp}$ (middle panel), and dimensionless expansion parameter, $\zeta$ (bottom panel), for AP and QP CMEs. The plotting conventions are the same as in Figure~\ref{fig:Np_Tp}.}
    \label{fig:Vp_Vexp_Zeta}
\end{figure}

The top panel of Figure~\ref{fig:Vp_Vexp_Zeta} shows the mean proton bulk speed, $V_{\rm p}$ as a function of heliocentric distance for the two solar cycle phases.

The proton bulk speed exhibits only a weak dependence on heliocentric distance. AP CMEs generally have higher $V_{\rm p}$ than QP CMEs over the radial range sampled by both phases, although the AP values show substantial variation among the radial bins. The fitted relationships are
\begin{equation}
V_{\rm p,AP}=(449.1\pm117.7)\,r^{-0.08\pm0.28}
\end{equation}
\begin{equation}
V_{\rm p,QP}=(392.9\pm6.7)\,r^{0.15\pm0.07}
\end{equation}
for AP and QP, respectively. The fitted exponents indicate a weak negative radial trend during AP and a positive trend during QP, although the substantial uncertainty in the AP exponent limits the interpretation of its radial dependence. The slope-difference test does not establish a statistically significant difference between the AP and QP radial slopes ($p=0.206$). The joint $F$-test rejects a common radial relationship ($p=0.0033$), indicating the difference between the AP and QP relationships despite  the absence of a statistically significant slope difference. 

An interaction with the ambient solar wind can modify CME speed during propagation, with the effect depending in part on the difference between the CME and solar wind speeds \citep{Gopalswamy2001,Cargill2004,Vrsnak2013,AlHaddad2019}. CMEs propagating faster than the ambient solar wind tend to decelerate, whereas slower CMEs may accelerate toward the solar wind speed \citep{Lindsay1999,Gopalswamy2000,Salman2020}. However, the present analysis does not establish whether the AP and QP CMEs were respectively faster or slower than the surrounding solar wind. The observed trends therefore cannot be attributed to different acceleration or deceleration rates between the two solar cycle phases.

To assess whether the phase-dependent differences in $V_{\rm p}$ are specific to the ME or also present in the ambient solar wind, we performed the same radial analysis for the pre-SW intervals (Appendix~\ref{app:preSW_Vp}).
The pre-SW speed exhibits weak radial dependence, with fitted exponents of $-0.04\pm0.04$ for AP and $0.26\pm0.21$ for QP, while the slope difference test indicates no statistically significant difference between the slopes ($p=0.052$). The higher speeds observed in both the ME and pre-SW during AP than QP are consistent with our previous near-1~au findings \citep{Olufadi2026} and broadly consistent with reported solar cycle variations in CME speeds near the Sun \citep{Gopalswamy2004} and ICME velocity characteristics near 1~au \citep{Jian2006}.

\subsection{Expansion Speed}
\label{subsec:Vexp_Varia}

While the bulk speed describes the propagation of the ME through the heliosphere, the expansion speed ($V_{\rm exp}$) features its local radial expansion. In the middle panel of Figure~\ref{fig:Vp_Vexp_Zeta}, we examine how $V_{\rm exp}$ evolves with heliocentric distance during AP and QP. Unlike the weak radial dependence of $V_{\rm p}$ , the expansion speed fits suggest different trends between the two phases, with $V_{\rm exp}$ remaining nearly constant during AP but increasing with heliocentric distance during QP. The fitted relationships are
\begin{equation}
V_{\rm exp,AP}=(30.5\pm2.5)\,r^{-0.12\pm0.19}
\end{equation}
\begin{equation}
V_{\rm exp,QP}=(23.0\pm8.4)\,r^{1.35\pm1.02}
\end{equation}
for AP and QP respectively. The test of slope difference indicates a statistically significant difference between the AP and QP radial trends ($p=0.0018$), while the joint $F$-test rejects a common radial relationship ($p=2.7\times10^{-4}$). These results indicate a solar cycle dependence in the radial evolution of CME expansion speed.

The different radial trends in CME expansion speed during AP and QP may be related to the evolving pressure balance between the ME and the surrounding solar wind. CME expansion is influenced by the internal ME pressure relative to the external solar wind pressure, both of which evolve with heliocentric distance \citep{Klein1982,Demoulin2009,Gulisano2010,Gopalswamy2015,Lugaz2020}. The stronger magnetic fields observed in AP CMEs may contribute to their higher expansion speeds through greater internal magnetic pressure relative to the surrounding solar wind, whereas the weaker fields during QP may contribute to lower expansion speeds. Differences in how the internal and external pressures evolve with heliocentric distance could therefore contribute to the distinct radial dependencies of $V_{\rm exp}$ during AP and QP.

The fitted $V_{\rm exp}$ magnitudes at 1~au provide a reference point for comparing the present results with previous near-Earth measurements. Both magnitudes are consistent with expansion speeds reported in \citet{RichardsonCane2010,Jian2018,Nieves-Chinchilla2018,Lugaz2020}. In particular, the AP value is close to the mean $V_{\rm exp}$ of $32~\mathrm{km\,s^{-1}}$ reported by \citet{Lugaz2020}, whereas the QP value is lower. The radial dependencies obtained here represent the statistical variation of local CME expansion with heliocentric distance rather than the expansion of individual CMEs.

\subsection{Dimensionless Expansion Parameter}
\label{subsec:Dimensnl_Vp_Varia}

To further examine this local expansion behavior, we consider the dimensionless expansion parameter $\zeta$ (bottom panel of Figure~\ref{fig:Vp_Vexp_Zeta}), which describes the expansion relative to the ME propagation speed and spatial scale \citep{Demoulin2009,Gulisano2010}. We assess whether the phase-dependent differences identified in $V_{\rm exp}$ persist when expansion is expressed in normalized form.

$\zeta$ shows little radial variation during AP, while the QP fit shows a positive but constrained radial dependence. The fitted relationships are
\begin{equation}
\zeta\rm_{AP}=(0.71\pm0.08)\,r^{-0.06\pm0.20}   
\end{equation}
\begin{equation}
\zeta\rm_{QP}=(0.68\pm0.09)\,r^{0.52\pm0.67}   
\end{equation}
for AP and QP, respectively. The slope difference test indicates no statistically significant difference between the AP and QP radial slopes ($p=0.2168$), while the joint $F$-test does not reject a common radial relationship ($p=0.2259$). Unlike $V_{\rm exp}$, which exhibits significant phase-dependent radial trends, $\zeta$ shows no statistically significant solar cycle phase dependency in its radial evolution, suggesting that differences in ME propagation speed may contribute to the observed separation in $V_{\rm exp}$ \citep{Demoulin2009}. 

Previous investigations have found $\zeta$ values of order unity for relatively unperturbed MEs in the inner heliosphere. \citet{Demoulin2008} obtained a characteristic value near $0.8$, while \citet{Gulisano2010} reported values near $0.9$ for non-perturbed CMEs. \citet{Lugaz2020} reported $\zeta_{\rm fit}=0.95\pm1.05$ from velocity-profile fitting and $\zeta_{\rm mes}=0.43\pm0.52$ using the measured front-to-rear velocity difference, with the latter comparable to the value of approximately $0.45$ reported by \citet{RichardsonCane2010}. The AP and QP values obtained here are therefore consistent with the range of $\zeta$ values reported in these studies.

\section{Radial Evolution of CME Duration and Width}
\label{sec:CME_Duration}

We next investigate the radial evolution of sheath and ME durations and ME width during AP and QP to determine whether their temporal evolution with heliocentric distance depends on solar cycle phase.

\subsection{Sheath Duration}
\label{subsec:SH_Duration}

\begin{figure}[t]
\centering
\includegraphics[width=\columnwidth]{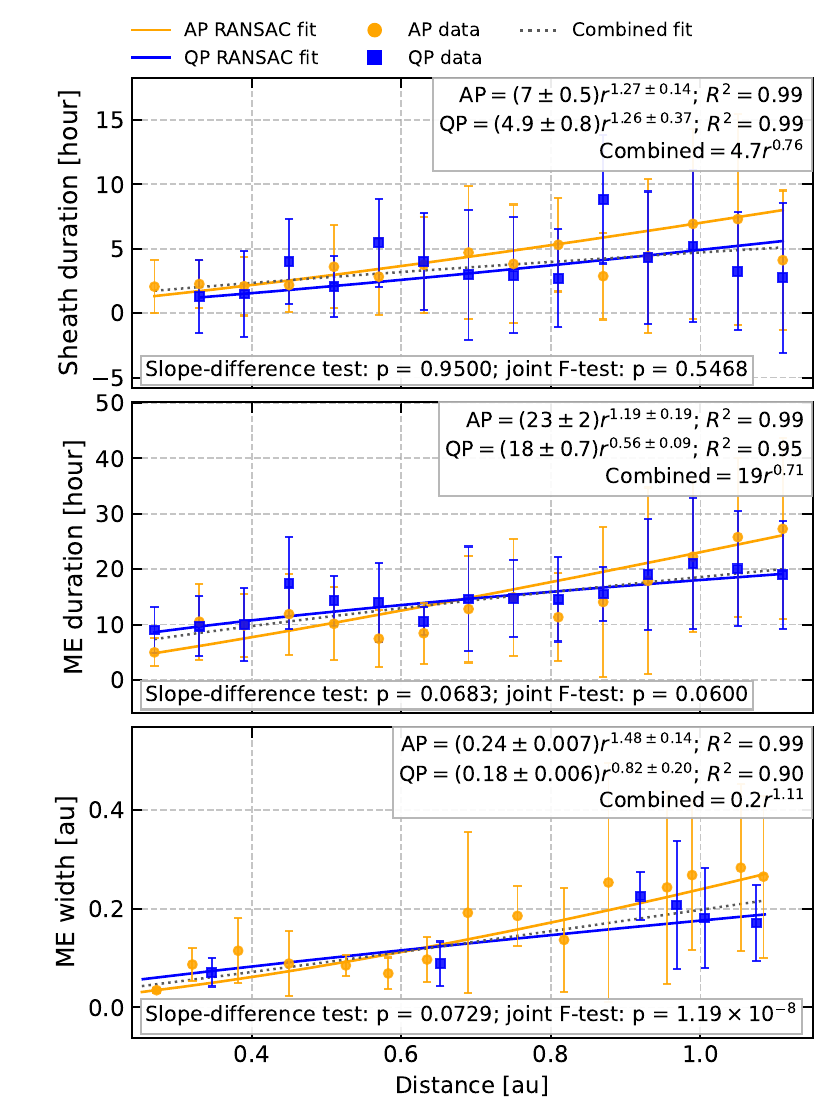}
\caption{Radial evolution of the mean sheath duration (top panel), ME duration (middle panel), and ME radial width (bottom panel) for AP and QP CMEs. The plotting conventions are the same as in Figure~\ref{fig:Np_Tp}.}
\label{fig:SH_ME_Width}
\end{figure}

Top panel of Figure~\ref{fig:SH_ME_Width} shows the mean sheath duration as a function of heliocentric distance for AP and QP CMEs.

The sheath duration increases with heliocentric distance during both phases, with AP events exhibiting larger mean durations over much of the sampled radial range. The corresponding power-law fits are $D_{\rm AP}=(7.0\pm0.5)r^{1.27\pm0.14}$ and $D_{\rm QP}=(4.9\pm0.8)r^{1.26\pm0.37}$ for AP and QP, respectively, with $R^2=0.99$ for both phases.  The slope difference test is not significant ($p=0.95$), and the joint $F$-test likewise provides no evidence that separate AP and QP radial relationships are required ($p=0.55$). Thus, the radial scaling of sheath duration cannot be statistically distinguished between AP and QP CMEs.

The increase in sheath duration observed for both AP and QP CMEs is consistent with previous multiple spacecraft observations \citep[e.g., see][]{Janvier2019,Temmer2022}. 
The substantial event-to-event variability within individual distance bins suggests that sheath duration is influenced by factors such as sheath spatial thickness, propagation speed, and spacecraft crossing geometry \citep{Kilpua2017,Salman2020}

\subsection{ME Duration}
\label{subsec:ME_Duration}

The middle panel of Figure~\ref{fig:SH_ME_Width} shows the radial evolution of the ME duration during AP and QP. The ME duration increases with heliocentric distance during both phases, with AP events exhibiting longer mean durations. The corresponding power-law fits are $D_{\rm AP}=(23\pm2)r^{1.19\pm0.19}$ and $D_{\rm QP}=(18\pm0.7)r^{0.56\pm0.09}$ for AP and QP respectively. The AP fit has a larger nominal exponent than the QP fit. However, neither the slope difference test ($p=0.0683$) nor the joint $F$-test ($p=0.0600$) reaches the adopted significance threshold of $p<0.05$. The radial evolution of ME duration does not exhibit a statistically significant difference between AP and QP at the 95\% confidence level.
Studies have reported solar cycle variations in CME size and expansion speed \citep{Dasso2012,Gopalswamy2015}, providing broader context for the possible phase dependence of ME duration. Since the observed duration depends on both the spatial extent of the ME and its passage speed, we next examine the radial evolution of ME width to investigate its spatial expansion more directly.

\subsection{ME Width}
\label{subsec:ME_Width}

The bottom panel of Figure~\ref{fig:SH_ME_Width} shows that ME width increases with heliocentric distance during both AP and QP, although considerable scatter is observed. 
The corresponding power-law fits are $W_{\rm AP}=(0.24\pm0.007)r^{1.48\pm0.14}$ and $W_{\rm QP}=(0.18\pm0.006)r^{0.82\pm0.20}$ for AP and QP respectively. Although the AP exponent is nominally larger, the slope difference test ($p=0.0729$) does not establish a statistically significant difference between the radial exponents at the 95\% confidence level. However, the joint $F$-test ($p=1.19\times10^{-8}$) rejects a common relationship indicating solar-cycle phase dependence.

The combined ME width follows $W=0.2r^{1.11}$, with a steeper radial dependence than the commonly reported magnetic cloud and CME size relationships \citep{Bothmer1998,Liu2005,Gulisano2010,Lugaz2012,NievesChinchilla2012}. The QP exponent ($0.82\pm0.20$) is comparable to the previously reported range, whereas the AP exponent ($1.48\pm0.14$) is considerably larger. The AP width coefficient ($0.24$ au) is close to the characteristic values near 1 au reported in earlier studies, while the QP coefficient ($0.18$ au) is slightly smaller. The positive exponents are consistent with radial expansion during both phases, with the larger AP exponent suggesting stronger radial growth. This difference may reflect variations in the pressure balance between the ME and the surrounding solar wind, which can influence its expansion \citep{Gulisano2010,Lugaz2020}

\section{Discussion}
\label{sec:Discussion}
\subsection{Implications for CME Expansion Geometry}

\label{subsec:CME_geometry}

The combined radial fits show comparable decreases in $|B_j|$ and $|B_k|$, with exponents of $-1.60$ and $-1.52$, respectively, consistent with the similar radial scalings reported in previous study \citep{Yu2024,Olufadi2026}. However, separating CMEs by solar cycle phase reveals differences that are not apparent in the combined analysis. While no statistically significant AP--QP difference is established for the radial evolution of $|B_j|$, $|B_k|$ exhibits a significantly steeper radial decrease during AP. During QP, $|B_k|$ also shows a nominally shallower radial decrease than $|B_j|$. These findings motivate examining whether the phase-dependent magnetic field evolution is associated with differences in flux-rope expansion geometry.

The axial magnetic field component, $|B_j|$, provides information about the expansion of the flux-rope cross section. Under approximate conservation of axial magnetic flux, the axial field strength decreases as the cross-sectional area increases \citep{Demoulin2009}. The absence of a statistically significant AP--QP difference in the radial decay of $|B_j|$ provides no statistically established evidence for different cross-sectional expansion rates between the two phases, assuming approximate flux conservation. The poloidal component, $|B_k|$, provides a complementary constraint because its evolution depends on both transverse expansion and axial elongation \citep{Demoulin2009}. If the similar $|B_j|$ decay rates reflect comparable cross-sectional expansion, the slower decrease of $|B_k|$ during QP may indicate weaker axial elongation relative to AP. However, this interpretation remains conditional, because the magnetic field components alone do not uniquely determine the evolution of the flux-rope dimensions \citep{Demoulin2009}.

The ratio $|B_j|/|B_k|$ provides an additional diagnostic of the relative evolution of the magnetic field components. For an idealized cylindrical flux rope with approximately conserved axial and poloidal magnetic flux, $B_{\rm axial}\propto S^{-2}$ and $B_{\rm poloidal}\propto (SL)^{-1}$, where $S$ and $L$ represent the characteristic transverse size and axial length, respectively \citep{Demoulin2009}. Consequently, $B_{\rm axial}/B_{\rm poloidal}\propto L/S$, suggesting that the relative strengths of these idealized field components may provide information about the relative axial and transverse expansion. In the present analysis, however, the ratio $|B_j|/|B_k|$ is calculated from event-averaged absolute MVA components rather than characteristic axial and poloidal fields derived from a cylindrical flux-rope model. Therefore, its radial evolution can be compared qualitatively with the idealized scaling but cannot be used to directly determine the flux-rope aspect ratio $L/S$ without further assumption. Although the fitted ratios exhibit a nearly constant radial trend during AP and a nominal decrease during QP, the joint $F$-test does not reject a common radial relationship at the 95\% confidence level ($p=0.0841$). Thus, the ratio analysis does not independently establish a solar cycle phase dependence in flux-rope expansion geometry.

Complementing these magnetic field based diagnostics, the significant joint $F$-test for ME radial width suggests that the AP and QP populations follow different radial-width relationships, potentially reflecting differences in their characteristic CME sizes rather than distinct radial growth rates. The dimensionless expansion parameter $\zeta$ shows no significant AP--QP difference in its radial evolution, unlike the absolute expansion speed $V_{\rm exp}$. Since $\zeta$ normalizes the measured expansion-related velocity gradient by the CME propagation speed and heliocentric distance \citep{Demoulin2009,Gulisano2012}, differences in propagation speed and ME size may contribute to the observed phase dependence of $V_{\rm exp}$.

Overall, the significantly different radial evolution of $|B_k|$, together with the absence of a significant AP--QP difference in $|B_j|$, suggests that the magnetic field components respond differently to heliospheric propagation conditions. In the framework of \citet{Demoulin2009}, magnetic cloud expansion is driven primarily by the decrease in surrounding solar wind pressure, while the evolution of the axial and poloidal fields also depends on transverse expansion and axial elongation. Interactions with the ambient solar wind may further modify the magnetic structure and expansion geometry \citep{Riley2003,Demoulin2009}. These mechanisms provide possible explanations for the observed phase-dependent magnetic field evolution.

\section{Summary}
\label{sec:Summary}
In this study, we investigate whether the radial evolution of CME properties depends on solar cycle phase using multiple spacecraft \textit{in situ} observations from the HELIO4CAST ICMECAT \citep[]{Moestl2026}. We separate the observations into active-phase (AP) and quiet-phase (QP) populations. This approach allows us to distinguish properties that follow similar radial evolution during AP and QP from those that exhibit a solar cycle dependent evolution. Throughout the analysis, we distinguish between differences in the radial slopes of the AP and QP relationships and differences in the overall fitted relationships, as assessed by the OLS slope difference and joint $F$-tests, respectively.
The main findings are summarized as follows:
\begin{itemize}
\item A clear solar cycle dependence emerges in the magnetic field evolution. $B_{\rm ME}$ decreases more rapidly during AP ($r^{-1.72}$) than during QP ($r^{-1.48}$), and this difference remains significant over the radial range sampled by both phases. Significant AP--QP differences are also found in the radial evolution of the front and rear magnetic fields. Among the MVA field components, only $|B_k|$ exhibits a significant AP--QP difference, decreasing more rapidly during AP, whereas $|B_j|$ shows no statistically significant difference in its radial evolution between the two phases.

\item The plasma properties exhibit these degrees of solar cycle dependence. $N_p$ inside the ME decreases more rapidly during QP than AP, with a significant slope difference, although the joint $F$-test does not reject a common radial relationship. $T_p$ decreases during AP but remains poorly constrained during QP. Although the $T_p$ slopes are not significantly different, the joint $F$-test indicates different radial relationships. $V_p$ varies weakly with heliocentric distance, and AP CMEs are faster than QP CMEs. While their radial slopes are not significantly different, the joint $F$-test rejects a common speed relationship.

\item The radial evolution of $V_{\rm exp}$ differs significantly between AP and QP, with AP CMEs exhibiting larger expansion speeds. However, $\zeta$ shows no statistically significant AP--QP difference in its radial evolution. The ME radial width also exhibits different overall radial relationships between the two phases, although its radial slopes are not significantly different.
\item Other properties do not exhibit statistically significant differences in their radial relationships between AP and QP. These include $|B_j|$, $|B_j|/|B_k|$, $\zeta$, and the sheath and ME durations. The absence of significant differences in these properties indicates that solar cycle dependence is not established uniformly across all aspects of CME evolution.

\end{itemize}

Taken together, these results suggest that the solar cycle dependence of CME evolution may reflect a combination of differences in eruption conditions and the interplanetary environment encountered during propagation. Differences in the relative contributions of active-region and quiet-Sun eruptions may contribute to the stronger magnetic fields and higher speeds observed for AP CMEs at smaller heliocentric distances. Their subsequent evolution may also be influenced by differences in the surrounding solar wind and IMF, which affect CME expansion and magnetic field decay. 

Further investigation of the solar cycle dependence of CME evolution will require improved observational coverage, particularly during QP at small heliocentric distances, where measurements remain limited. Additional observations from PSP and Solar Orbiter during the next quiet phase are expected to help address this limitation over the coming years. Measurements from BepiColombo near Mercury and ESCAPADE at Mars may further extend the heliocentric coverage, enabling more robust comparisons of CME evolution across solar cycle phases and a wider range of heliocentric distances.

\appendix

\section{Radial Evolution of the Pre-Event Solar Wind}
\label{app:preSW}

To assess whether the solar cycle dependence identified in the ME properties could reflect corresponding differences in the ambient solar wind, we examined the radial evolution of the magnetic field strength and proton bulk speed in the pre-SW interval preceding each event. These measurements provide a reference for determining whether the AP--QP differences observed within the ME are accompanied by similar phase-dependent behavior in the upstream solar wind.

\subsection{Magnetic Field Strength}
\label{app:preSW_B}

Figure~\ref{fig:preSW_combined}(a) shows the radial variation of the mean pre-SW magnetic field strength for the AP and QP populations. The magnetic field decreases strongly with heliocentric distance during both phases and is generally stronger during AP than QP. The fitted relationships are

\begin{equation}
B_{\rm pre-SW,AP}=(7.7\pm0.6)\,r^{-1.73\pm0.15},
\end{equation}
\begin{equation}
B_{\rm pre-SW,QP}=(5.0\pm0.2)\,r^{-1.38\pm0.10},
\end{equation}

with $R^{2}=0.93$ and $0.91$ for AP and QP, respectively. The joint $F$-test rejects a single common relationship for the AP and QP populations ($p=6.98\times10^{-8}$), indicating a systematic difference between their upstream magnetic environments. In contrast, the slope-difference test does not establish a statistically significant difference between the AP and QP radial slopes ($p=0.1345$). This differs from the ME magnetic field, for which the AP--QP slope difference is significant ($p=0.0001$). The upstream analysis therefore indicates that solar cycle differences are already present in the ambient magnetic field strength, but does not show a significant phase dependence in its radial decay rate comparable to that observed within the ME.

\subsection{Bulk Speed}
\label{app:preSW_Vp}

\begin{figure}[t]
    \centering

    \begin{minipage}[b]{0.5147\textwidth}
        \centering
        \includegraphics[width=\linewidth]{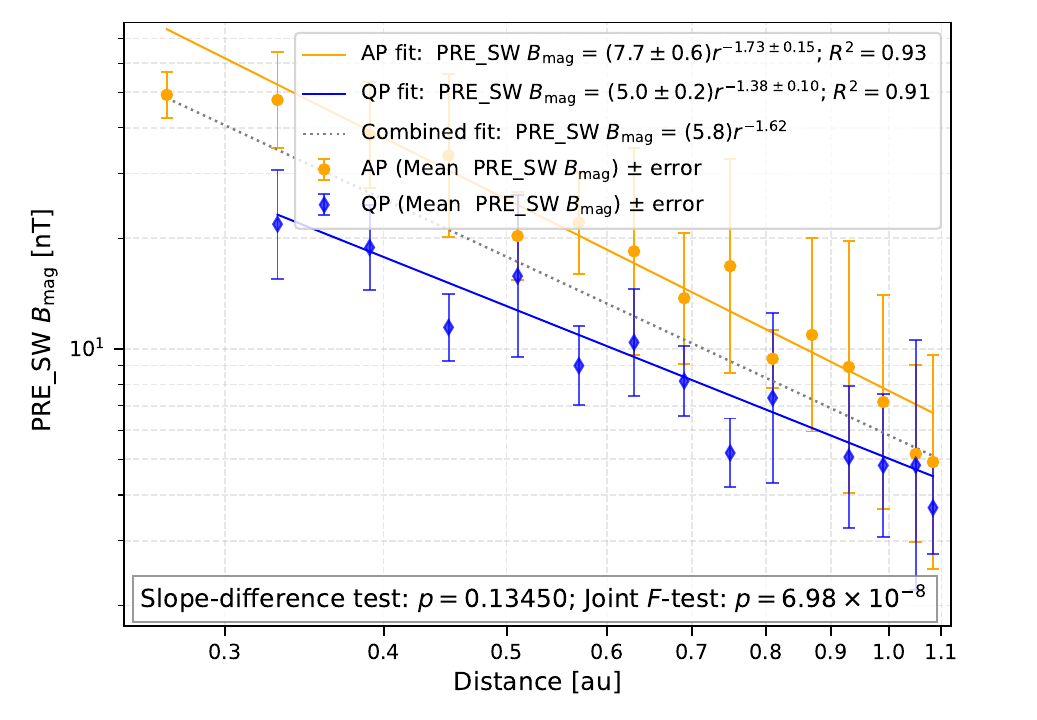}
    \end{minipage}
    \hfill
    \begin{minipage}[b]{0.48\textwidth}
        \centering
        \includegraphics[width=\linewidth]{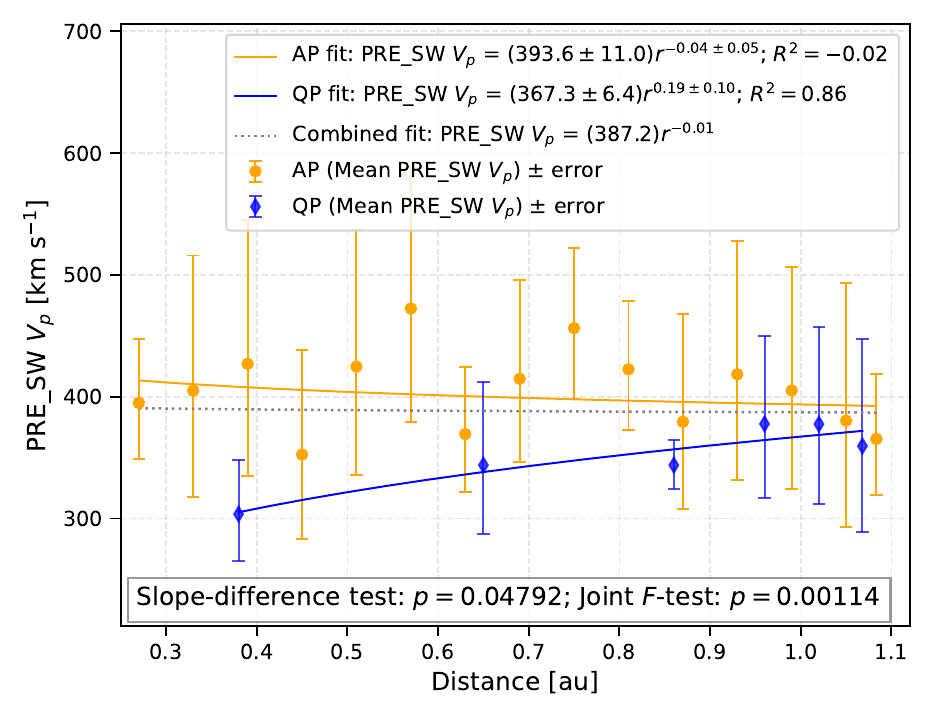}
    \end{minipage}

    \caption{Radial evolution of the pre-event solar wind properties for AP and QP events: (a) mean pre-SW magnetic field strength and (b) mean pre-SW proton bulk speed. Symbols, error bars, and fitted lines in the left panel (a) follow the conventions of Figure~\ref{fig:Bmag}, while those in the right panel (b) follow the conventions of the top panel of Figure~\ref{fig:Vp_Vexp_Zeta}.}

    \label{fig:preSW_combined}
\end{figure}

Figure~\ref{fig:preSW_combined}(b) shows the radial variation of the mean proton bulk speed in the pre-SW intervals for AP and QP. In contrast to the strong radial decrease of the pre-SW magnetic field, the upstream bulk speed exhibits relatively weak radial dependence. The fitted relationships are
\begin{equation}
V_{\rm pre-SW,AP}=(393.6\pm11)\,r^{-0.04\pm0.05}
\end{equation}
\begin{equation}
V_{\rm pre-SW,QP}=(367.3\pm6.4)\,r^{0.19\pm0.10}
\end{equation}

with $R^{2}=-0.02$ and $0.86$ for AP and QP, respectively. The AP relationship is nearly independent of distance, whereas the QP fit has a positive nominal exponent. The slope difference test indicates a statistically significant difference between the AP and QP radial slopes ($p=0.04792$). The joint $F$-test also rejects a single common relationship for the two populations ($p=0.00114$).

The pre-SW behavior qualitatively resembles that observed within the ME, where the AP and QP fits also have weak negative and positive exponents, respectively, although the pre-SW slope difference is statistically significant. This similarity indicates that the phase-dependent differences in ME bulk speed occur against an ambient solar wind that itself exhibits AP--QP differences in bulk speed. The ME speed separation therefore cannot be interpreted solely as evidence for different rates of dynamical evolution of AP and QP CMEs with heliocentric distance.

\subsection{Robustness of the Poloidal-Field Result to the $B_i$ Component}
\label{app:Bik}

\begin{figure}[t]
    \centering
    \begin{minipage}[b]{0.48\textwidth}
        \centering
        \includegraphics[width=\linewidth]{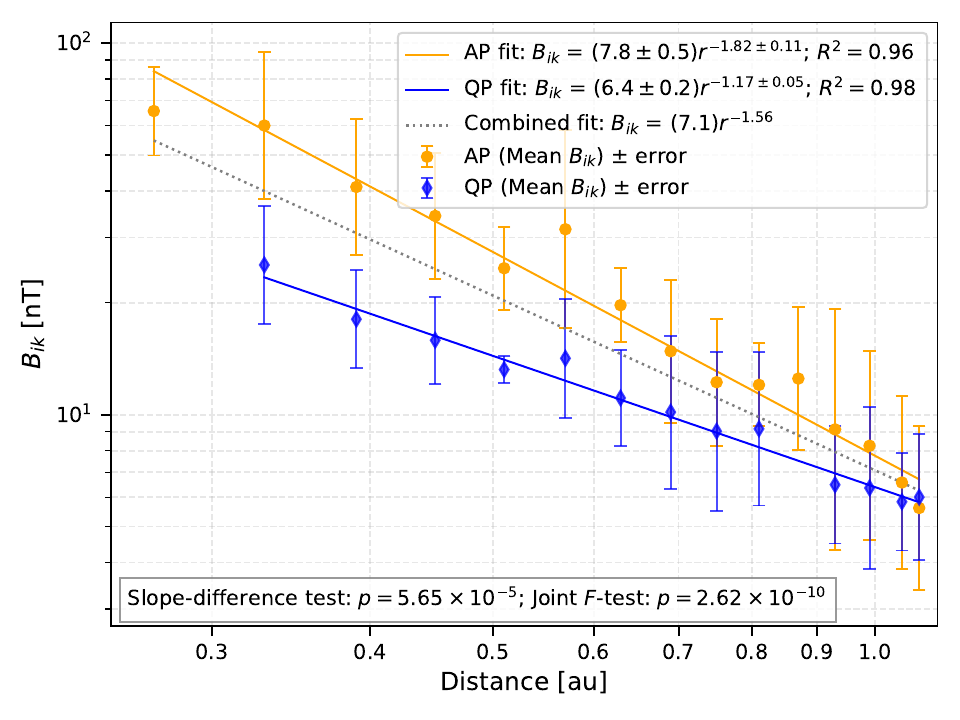}
    \end{minipage}
    \hfill
    \begin{minipage}[b]{0.48\textwidth}
        \centering
        \includegraphics[width=\linewidth]{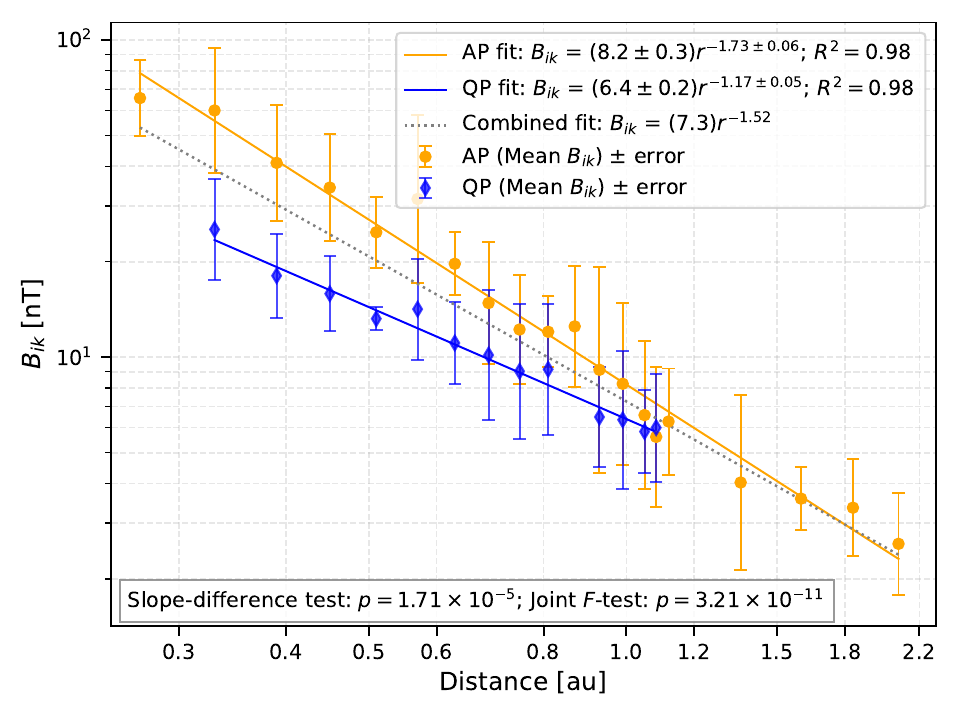}
    \end{minipage}
    \caption{Radial evolution of the combined perpendicular-field magnitude, $B_{ik}=(B_i^2+B_k^2)^{1/2}$, for AP and QP CMEs: (a) over the radial range sampled by both phases and (b) over the full radial range, including the additional AP measurements provided by Juno. Symbols, error bars, and fitted relationships in both panels follow the conventions of Figure~\ref{fig:Bmag}.}
    \label{fig:Bik_robustness}
\end{figure}

The analysis of $|B_k|$ in Section~\ref{subsec:Bk_Varia} shows a significantly steeper radial decrease during AP than during QP. Because $B_k$ represents one of the MVA components perpendicular to the inferred flux-rope axis, a spacecraft crossing with a finite impact parameter may also contain a contribution from $B_i$ to the magnetic field in the plane perpendicular to the axis. We therefore repeated the analysis using the combined perpendicular-field magnitude,
\begin{equation}
B_{ik}=\left(B_i^2+B_k^2\right)^{1/2}.   
\end{equation}
Figure~\ref{fig:Bik_robustness} shows the radial evolution of $B_{ik}$ over the radial range sampled by both AP and QP and over the full radial range including the additional AP measurements provided by Juno.

Over the radial range sampled by both AP and QP, the fitted relationships are
\begin{equation}
B_{ik,\rm AP}=(7.8\pm0.5)r^{-1.82\pm0.11}  
\end{equation}
\begin{equation}
B_{ik,\rm QP}=(6.4\pm0.2)r^{-1.17\pm0.05}   
\end{equation}
for AP and QP, respectively. The slope difference test indicates a statistically significant difference between the AP and QP radial slopes ($p=5.65\times10^{-5}$), while the joint $F$-test rejects a common radial relationship ($p=2.62\times10^{-10}$).

When the full radial range, including the additional AP measurements provided by Juno, is considered, the fitted relationships are
\begin{equation}
B_{ik,\rm AP}=(8.2\pm0.3)r^{-1.73\pm0.06}   
\end{equation}
\begin{equation}
B_{ik,\rm QP}=(6.4\pm0.2)r^{-1.17\pm0.05}   
\end{equation}

for AP and QP, respectively. The slope-difference test remains statistically significant ($p=1.71\times10^{-5}$), and the joint $F$-test again rejects a common radial relationship ($p=3.21\times10^{-11}$).

These results closely reproduce the phase-dependent radial evolution obtained from $|B_k|$ alone. In particular, over the common radial range, the $|B_k|$ exponents of $-1.89\pm0.11$ for AP and $-1.20\pm0.11$ for QP are comparable to the corresponding $B_{ik}$ exponents of $-1.82\pm0.11$ and $-1.17\pm0.05$, respectively. Thus, inclusion of $B_i$ does not alter the principal result that the magnetic field perpendicular to the inferred flux-rope axis decreases more rapidly with heliocentric distance during AP than during QP.

\begin{acknowledgments}
We give thanks to the National Science Foundation (NSF) grant AGS1954983 and the National Aeronautics and Space Administration (NASA) under the grants 80NSSC21K0463 and 80NSSC20K0197 for supporting this research.
This work is also supported by ERC grant (HELIO4CAST, 10.3030/101042188), funded by the European Union. Views and opinions expressed are those of the author(s) only and do not necessarily reflect those of the European Union or the European Research Council Executive Agency. Neither the European Union nor the granting authority can be held responsible for them.
\end{acknowledgments}

\bibliographystyle{aasjournalv7}
\bibliography{sample701}{}

\end{document}